\documentclass[11pt,letterpaper]{article}
\usepackage[T1]{fontenc}
\usepackage{lmodern,amsmath,booktabs,graphicx,array,xcolor,float}
\usepackage[letterpaper,left=0.88in,right=0.88in,top=0.75in,bottom=0.77in,footskip=0.39in]{geometry}
\definecolor{ink}{HTML}{182C36}
\definecolor{teal}{HTML}{145F59}
\usepackage[colorlinks=true,urlcolor=teal,citecolor=teal,linkcolor=teal,pdfauthor={John Pezzulli},pdftitle={Lossless Compression of NVFP4 Expert Scales for Long-Context MoE Serving}]{hyperref}
\makeatletter
\renewcommand{\section}{\@startsection{section}{1}{\z@}{-2.0ex plus -.4ex minus -.2ex}{.72ex}{\normalfont\Large\bfseries\color{ink}}}
\renewcommand{\subsection}{\@startsection{subsection}{2}{\z@}{-1.5ex plus -.2ex minus -.1ex}{.48ex}{\normalfont\large\bfseries\color{ink}}}
\long\def\@makecaption#1#2{\vskip\abovecaptionskip\small\noindent\textbf{#1.} #2\par\vskip\belowcaptionskip}
\makeatother
\newcommand{\fig}[4]{\begin{figure}[H]\centering\includegraphics[width=#2\linewidth]{figures/#1.pdf}\caption{#4}\label{#3}\end{figure}}
\title{Lossless Compression of NVFP4 Expert Scales\\[3pt]for Long-Context MoE Serving}
\author{John Pezzulli}
\date{December 2026}
\makeatletter
\renewcommand{\@maketitle}{\begin{center}{\LARGE\bfseries\color{ink}\@title\par}\vspace{0.7em}{\large\@author}\par Penny Royal project\quad$\cdot$\quad\@date\end{center}}
\makeatother
\renewenvironment{abstract}{\begin{quotation}\small\noindent\textbf{Abstract.} }{\end{quotation}}
\begin{document}
\maketitle
\begin{abstract}
In NVIDIA's NVFP4 format, every sixteen four-bit weights share an eight-bit scale. These scales can occupy several gigabytes on one inference GPU. We study how much of this memory a serving runtime can recover for its key--value (KV) cache. On a Flash-Next mixture-of-experts (MoE) checkpoint, a four-bit range code with exact literal escapes reduced 7.03 GiB of routed-expert scales to 3.87 GiB. The loader verifies the reconstructed FP8 bytes before releasing the prepared scale allocations. Two gate/up layouts had identical encoded size, yet changing their storage order and staging code reduced a 24-row expert-layer call from 680 to 328 microseconds. On one RTX PRO 6000, two cold-prompt replays achieved 2.25 and 2.02 times the scheduler prefill throughput of whole-layer expansion when the prefill kernels reconstructed tiles directly. The GPU KV pool grew from 1,134,720 tokens in the uncompressed release to 1,321,280 with packed scales, then to 1,336,128 after releasing startup scratch (+201,408 tokens, 17.75\%). Mean decode throughput was 3.5\% below the release at one request and 2.3\% below at six. Time to first token in that comparison rose from 4.79 to 6.12 seconds at 63,906 tokens and from 46.73 to 53.43 seconds at 489,921 tokens.
\end{abstract}

\section{Introduction}
On a memory-constrained inference GPU, retaining more conversation history competes directly with model storage. For an already quantized mixture-of-experts (MoE) model, the obvious place to look is the expert weights. Zstandard left all 7,488 sampled blocks of packed four-bit expert values at their original size or larger after alignment (450 MiB, up to 64 KiB per block). Across the 78.19 GiB GPU-bound checkpoint payload, the disk screen projected a 7.06 GiB archive saving, primarily from BF16 weights and FP8 expert scales. Some BF16 weights already change precision at load. We focused on the scales, whose bytes remain FP8 in the multiply and cluster in a narrow interval within each expert matrix.

This paper follows that observation through a serving implementation. The objective was roughly 250,000 additional GPU KV-pool tokens with at most a 15\% loss of native decode throughput. Pool capacity measures how many token positions the server can allocate across requests. A per-request context limit is a separate setting. Here the per-request limit remained 524,288 tokens.

Prior work has demonstrated lossless compression of NVFP4 scales~\cite{heilper} and GPU-resident reconstruction during serving on the same model family and GPU~\cite{b12x-serving}. We examine two choices a serving implementer faces. The order in which the scales are stored determines whether a group of GPU threads decodes just the bytes its multiply needs. The point at which scales are reconstructed determines how often the runtime writes them to device memory.

Recovering a layer into a temporary GPU buffer made the existing prefill operator easy to reuse. It also made the runtime rebuild the same 150 MiB region for every layer of every large prompt chunk. Recovering a tile in shared memory eliminated those writes. We time the old expansion directly and measure the remaining serving gap after moving reconstruction into the kernel.

There is a useful bound on the bandwidth benefit. Each scale accompanies eight bytes of packed weights. Reducing the scale stream by 44.9\% therefore removes only about 5.0\% of the combined weight and scale bytes for a tile read once. The memory saving persists across requests, while the balance between saved reads and extra decode instructions depends on the kernel and workload.

\newpage
\section{Scale representation and codec selection}\label{sec:codec}
\subsection{What is compressed}
The full model runs on one GPU (tensor-parallel degree one, TP1). Each of its 48 layers routes each token to ten of 512 experts. Each expert has gate, up and down matrices. Hidden width is 2,560 and intermediate width is 640. NVFP4 stores two E2M1 weights per byte and one E4M3 scale byte per 16 weights~\cite{nvfp4}. Each expert projection therefore occupies 819,200 bytes of packed values and 102,400 bytes of block scales. Across 73,728 projections, the routed experts occupy 56.25 GiB for packed values and 7.03125 GiB for block scales. We leave the four-bit values, global scales, draft weights and KV representation unchanged. The n-gram embedding rows reside in host RAM.

\subsection{A range code with literal escapes}
For each matrix, choose the lowest byte value $b$ whose 15-value interval $[b,b+14]$ covers the most entries. A scale byte $x$ inside that interval takes the four-bit code $x-b$. Every other byte takes code 15 and its original byte is appended to an ordered literal stream. Two codes share a byte, low nibble first. No floating-point conversion enters the codec.

A 16-bit offset into the matrix's literal stream anchors every 256 scales. An eight-bit offset relative to this anchor gives the literal start for each group of 32. Within the group, the decoder adds the number of preceding escape codes to these two offsets. Reading the resulting literal restores the original eight bits. For $n$ scale bytes containing $e$ exceptions, the four streams cost $n/2+n/32+2n/256+e$ bytes before descriptors and alignment. The descriptor identifies each region, the base and the format. A matrix can remain raw if encoding would expand it or its offsets cannot be represented. All 73,728 matrices in the measured checkpoint used the compressed representation. The runtime reported 89,253,737 literal bytes, or 1.18\% of all scale entries.

\subsection{Space and decoder cost}
The codec screen drew one expert uniformly from each consecutive group of 128 expert IDs in every layer, using seed 20261207. All three projections from each selected expert gave 576 matrices and 56.25 MiB of scale bytes. After the kernel's scale permutation, each candidate decoded back to those exact bytes. The most frequent 15 consecutive values covered 98.79\% of this sample. Reducing the range to seven values increased the literal fraction to 22.3\%.

\begin{table}[H]\centering\small
\begin{tabular}{@{}lrrr@{}}\toprule
Format & Sample (MiB) & Projected saving (GiB) & A4000 (GB/s)\\\midrule
Zstandard, 64 KiB frames & 27.13 & 3.64 & 11.5\\
Zstandard, 512 B frames & 32.13 & 3.02 & 5.2\\
Variable width per 32, no escapes & 33.23 & 2.88 & 76.4\\
\textbf{Four-bit range + literal escapes} & \textbf{31.02} & \textbf{3.15} & \textbf{91.1}\\\bottomrule
\end{tabular}
\caption{Lossless scale formats. Sample sizes include descriptors, offsets and padding. Projected savings weight the sample back to the full 7.03 GiB payload. GPU rates count decoded bytes written per second (decimal GB).}\label{tab:codec}\end{table}

The RTX A4000 screen wrote decoded scales to device memory. Zstandard used level 3, independent frames, no dictionary, and the CUDA backend of nvCOMP~\cite{nvcomp}. The 512-byte frame matches one physical scale tile. The longer frame improves the compression ratio but requires substantially more data to be decoded for an isolated tile. The range code retained 87\% of the 64 KiB format's projected savings and decoded 7.9 times as fast. The no-escape alternative chooses one width for each 32-scale group. On one Xeon core its vectorized decoder took 0.0453 ns per decoded byte, versus 0.0518 for the escape code. The ordering reversed on the GPU. The escape code decoded 19\% more bytes per second and occupied 2.21 MiB less in the sample. That combination and direct group access motivated its use in the expert kernels.

\newpage
\section{Getting the scales to the multiply}\label{sec:kernel}
The FlashInfer kernel library~\cite{flashinfer} prepares gate and up as a fused matrix and permutes scale bytes in 128-row by four-column groups for the block-scaled multiply. The first implementation encoded that prepared order directly. A gate/up thread block consumes 64 output rows from that group at a time. Its loader decoded 32 consecutive physical scale bytes and kept only 16. The adjacent output tile needed the complementary half. This repeated unpacking on the critical path even though the representation was compact.

At load time the revised encoder groups the eight-byte segments for each consuming half before encoding. Its decoder can unpack several adjacent scale bytes into a word and write the word to the required shared-memory positions. The down kernel consumes entire physical groups and retains the prepared ordering. All three projections still use the same range and literal rules. Figure~\ref{fig:order} illustrates the gate/up permutation within part of one group.

\fig{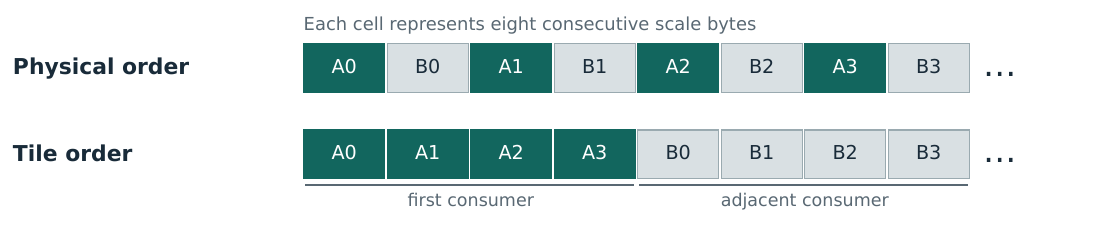}{.95}{fig:order}{A and B denote the two adjacent consumers' halves of a 16-byte run. Subscripts give run order. The drawing shows four of the 32 runs in a 512-byte physical block. Each half continues through run 31. The multiply receives the same FP8 tile in either layout.}

\fig{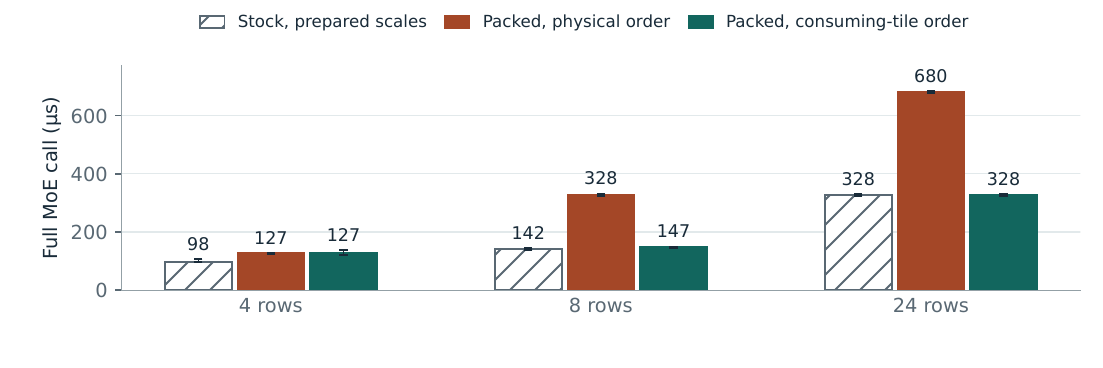}{1}{fig:operator}{Isolated full MoE calls on the RTX PRO 6000 with only gate/up compressed. Bars show medians in microseconds. Whiskers span the 5th to 95th sample percentiles. Stock denotes unmodified FlashInfer. The 24 active verification rows use a 32-row padded launch.}

Both packed arms in Figure~\ref{fig:operator} stored exactly 86,342,224 bytes for the full layer's scale container, including down. Both runs supplied prepared down scales to the multiply. At 24 active rows the paired raw controls took 327.7 and 331.3 microseconds. Stock took 327.6. The isolated first multiply fell from 579.0 to 209.0 microseconds with the new layout. At four rows both packed arms took 126.9 microseconds.

These operator timings use layer-24 checkpoint scales, synthetic routes, weights and activations, and warmed CUDA events. With down compression also enabled in a separate matched experiment, the 24-row call took 338.3 microseconds against 327.6 for stock.

\newpage
\section{Integrating packed weights into serving}\label{sec:serving}
\subsection{Weight ownership and the two execution paths}
The loader processes one layer at a time after ModelOpt and FlashInfer prepare the weights. It encodes the expert scales, expands them for comparison with the prepared FP8 bytes, and releases the original per-layer scale allocations before automatic KV sizing. The packed container owns the scale bytes throughout serving. Stable addresses for its payload and descriptors allow captured decode graphs to replay. A second isolated screen enabled all three projections. It found zero differing or unwritten bytes in 94,310,400 staged byte observations and exact first-multiply packed intermediates across the three launch widths. The final BF16 reduction accumulates contributions in an order that can vary between stock launches. The exact comparisons cover the scale bytes and the packed intermediate before this reduction.

Small batches use the monolithic expert kernels, which decode their scale tiles directly. Large prefill uses separate gate/up and down kernels. An initial packed implementation expanded all 512 experts' scales into a shared scratch allocation before each modular layer call. That expansion involved temporary flags, a cumulative sum to locate literals, a gather, and placement into the prepared layout. On 48 layers it wrote 7.03 GiB of final scale data per modular prompt chunk, in addition to its intermediate operations.

The direct-staging implementation changes the producer of each standard-grid prefill kernel. It keeps the existing asynchronous transfers for packed weights. The producer decodes its own scale tile into the same shared-memory stage the multiply already consumes. It counts the remaining hardware transfer bytes at the existing barrier. The producer warp publishes its arrival after its decoded stores are visible. The consumer retains its existing stage wait and reuse protocol. The timed build retained the scratch. The later build frees it after verification on paths that consume packed scales throughout.

\subsection{Experimental setup}
The serving test used the OrcaRouter Flash-Next ModelOpt NVFP4 checkpoint~\cite{orca} on one NVIDIA RTX PRO 6000 Blackwell Workstation Edition (96 GB, 450 W). SGLang~\cite{sglang} used BF16 as its model dtype, four-bit weights and activations in the target expert multiplies (W4A4), and FP8 E4M3 KV storage. The native NEXTN multi-token prediction path used adaptive verification widths, FR-Spec vocabulary reduction and the CUTLASS draft backend. The host cache was 32 decimal GB with NIXL file backing. The server allowed six running requests, 36 recurrent-state slots and 4,096-token prefill chunks. The GPU cache used 64-token pages and automatic sizing with a static memory fraction of 0.97. Decode used full CUDA graphs. Prefill graphs were disabled in the measured configuration. At full chunk size, the packed gate/up kernel used 32 token rows per tile (M32) and down used 128 (M128).

The raw reference is the published Penny Royal 3.2.0 qualification~\cite{penny}, measured on December 3. On December 8 the packed build replayed the same requests with matched sampling parameters, serving shape and power limit. The short-prompt decode workloads started with 136 input tokens per request, xhigh reasoning, temperature 1.0, top-$p$ 0.95, and a 32,768-token generation cap. C1 denotes one request. C6 denotes aggregate throughput while six requests are active. Native means weight each complete active-decode log interval by elapsed time. Peaks are the highest eligible native samples. Fill, drain, idle and partial intervals are excluded. Cold-prompt throughput uses either the scheduler's initial-prefill span or client time to first token (TTFT), as labeled. Each cold prompt had zero cached input tokens. The primary 64K packed comparison used warmed kernels. Each plotted cold-prompt value is one replay.

At 4,096 rows, switching only packed gate/up from M32 to M64 cut isolated gate/up time by 31--37\% across two routing patterns. Scheduler prefill rose from 4.69 to 4.89 s at 64K and fell from 44.46 to 40.26 s at 490K (one warmed replay per arm and prompt). We retained M32.

\newpage
\section{Serving results}\label{sec:results}
\begin{table}[H]\centering\small
\begin{tabular}{@{}llrrr@{}}\toprule
Requests & Scale path & Mean (tok/s) & Sampled peak (tok/s) & Intervals\\\midrule
1 & Prepared & 217.58 & 356.23 & 192\\
1 & Packed, direct staging & 210.05 & 381.27 & 222\\
6 & Prepared & 676.31 & 824.89 & 139\\
6 & Packed, direct staging & 660.46 & 771.26 & 141\\\bottomrule
\end{tabular}
\caption{Native generation throughput. The C6 test used the same six requests in both configurations. All six completed. Every eligible candidate interval at C1 and C6 used CUDA graphs.}\label{tab:decode}\end{table}

Direct staging retained 96.5\% of the raw mean decode rate at C1 and 97.7\% at C6 (Table~\ref{tab:decode}). A higher C1 sampled peak coexisted with a lower mean. The intervals summarize variation within each run.

\fig{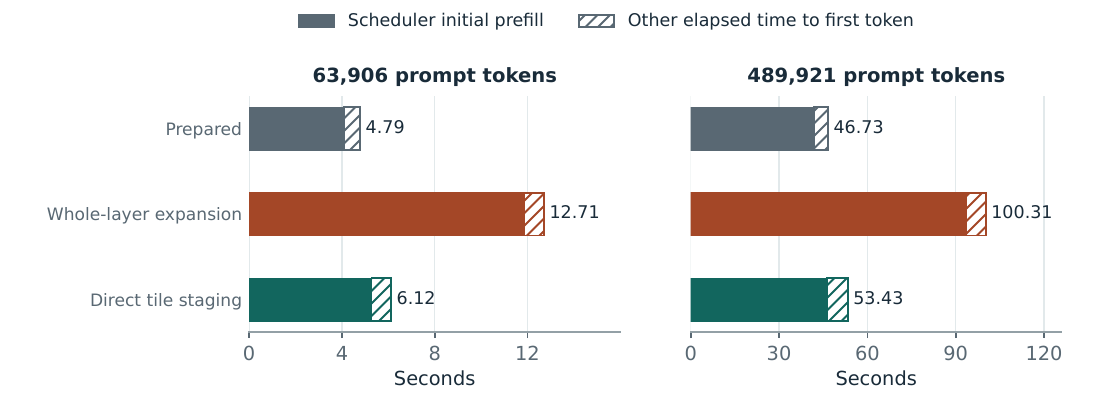}{1}{fig:cold}{Cold-prompt time through first token, split using scheduler and client timestamps. Hatched time is the remainder outside the scheduler's initial-prefill span. Each panel uses its own horizontal scale. Labels give total seconds.}

At 63,906 tokens, direct staging cut scheduler prefill from 11.85 to 5.28 seconds relative to whole-layer expansion, a 2.25-fold throughput improvement. The release took 4.09 seconds. At 489,921 tokens the corresponding times were 93.52, 46.22 and 41.98 seconds, a 2.02-fold improvement over expansion. Relative to release, scheduler prompt throughput fell 22.4\% and 9.2\%, respectively. Of the 6.70-second TTFT difference at 490K, 4.24 seconds fell inside scheduler prefill. The 64K request returned the requested marker and the 490K request recovered all three needles. A first direct-staging 64K request with cold kernels took 11.62 s through first token. The warmed-kernel cold-prefix run took 6.12 s. An immediate repeat reused 63,872 prompt tokens and reached its first token in 2.59 s.

Separate CUDA-event replays on the expansion build measured 5.37 seconds over 768 layer expansions at 64K and 36.90 seconds over 5,760 at 490K. The counts agree with 16 or 120 chunks times 48 layers. These correspond to 112.5 or 843.75 GiB of final scratch writes, derived from the layout. The 490K expansion build also produced TTFTs of 75.25 and 87.46 seconds in other runs. The uncompressed release recorded 42.11 seconds on a second uncached 490K run. The probes time the old expansion itself. The replacement producer shares a kernel with the multiply, and its cost remains unisolated.

\newpage
\section{Memory accounting and applicability}
The 48 packed containers use 4,160,589,184 bytes, including metadata, saving 3.156 GiB (44.9\%) of prepared scale storage. The throughput build retained 212.6 MiB of scratch for a net saving of 2.949 GiB. The next build used the same M32/M128 kernels and released the scratch after verifying all 48 layers, before automatic KV sizing.

\fig{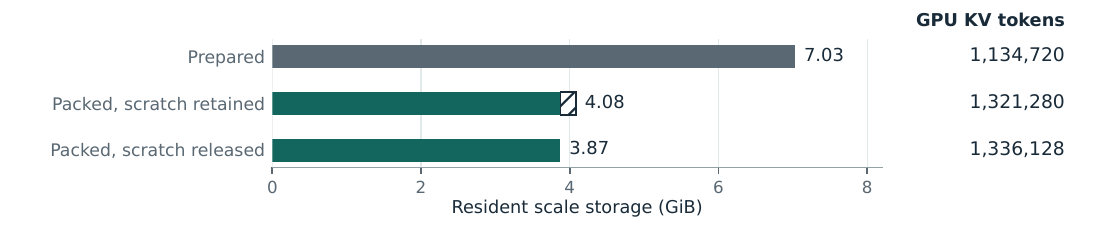}{1}{fig:memory}{Scale storage and the measured GPU KV pool on the RTX PRO 6000. Hatching marks the 212.6 MiB verification buffer. Both packed builds store the same scale payload.}

Releasing scratch added 14,848 pool tokens, taking the packed pool from 1,321,280 to 1,336,128 (Figure~\ref{fig:memory}). The gain over the release was 201,408 tokens, or 80.6\% of the 250,000-token target. At 14,144 bytes per token across target, draft and indexes, the extra 14,848 positions account for 200.3 MiB of the retired allocation. The full pool gain represents 2.653 GiB, leaving about 0.50 GiB of the scale-storage saving unattributed.

\subsection{Scaling to higher concurrency}
At six concurrent requests on one RTX PRO 6000, the packed build measured 2.3\% lower aggregate decode throughput than the uncompressed release. As concurrency increases, more tokens can route to the same expert and reuse a decoded scale tile. This can reduce the unpacking work per token. The extent of that reuse depends on routing patterns and how the kernel distributes work across GPU thread blocks. Blocks assigned the same expert can each reconstruct the tile independently when the routed rows span multiple blocks.

When additional work fills existing expert tiles, we expect the approach to scale favorably at higher concurrency on more powerful enterprise GPUs. Our available equipment did not allow us to verify that expectation.

\section{Related work}\label{sec:related}
Heilper and Singer~\cite{heilper} studied lossless compression of FP4 block-scale streams while retaining the packed four-bit values. NVIDIA distributes a distilled Flash-Next FP4-Local checkpoint with losslessly compressed routed-expert scales~\cite{nvidia-local}. The b12x project describes a per-row base, four-bit offsets and exact exceptions, with GPU reconstruction in expert kernels~\cite{b12x}. Our implementation chooses the base per expert projection and indexes the literals for reconstruction in 32-scale groups. The b12x Qwen TP1 serving record on RTX PRO 6000 reports an increase from 660,986 to 859,746 KV tokens under its own vLLM configuration~\cite{b12x-serving}. The checkpoint, runtime and workloads differ, so the two pool counts are meaningful within their own configurations.

QLoRA reduces the storage cost of scales through a second quantization step~\cite{qlora}. ZipServ fuses lossless decoding of BF16 weights with matrix multiplication~\cite{zipserv}. The present evaluation concerns bitwise recovery of the existing E4M3 scales in an ordinary ModelOpt checkpoint, the choice of their layout for FlashInfer's W4A4 expert kernels, and the resulting memory and time costs in long-context SGLang serving.

\newpage
\section{Conclusion}
Lossless expert-scale compression and retirement of its startup buffer recovered 201,408 KV positions on one GPU (+17.75\%). Eliminating whole-layer scale writes more than halved scheduler prefill time on both long prompts. Ordering gate/up scales by the tile that consumes them let the 24-row expert call match its prepared-scale control with the same encoded size. Two encodings with identical device-memory footprints can therefore carry markedly different costs at the multiply.

\section*{Experimental record}
The raw qualification ran at SGLang fork revision \texttt{8e3106c31d12} and is recorded by the public 3.2.0 tag \texttt{f3485d4e0455}~\cite{penny}. The packed whole-layer and direct-staging revisions were \texttt{accd7dd028cb} and \texttt{97cfa361d022}. Both used FlashInfer 0.7.5.post1 based on \texttt{61f84d721015}. The direct-staging patch was \texttt{506ca00550b2}. The startup-only scratch revision was \texttt{40ec381f64c5}. The packed implementation ships in Penny Royal 3.2.1~\cite{penny321}. The checkpoint download identifies revision \texttt{f24d2b68ff28}~\cite{orca}. The ancillary files include sampled expert IDs, serving measurements by arm, source revisions, and figure data and plotting code.

The startup-only build passed both uncached long-prompt checks. Client TTFT was 8.51 s at 63,906 tokens and 47.83 s at 489,921 tokens. The cached 63,906-token repeat reused 63,872 tokens and reached its first token in 0.93 s. Table~\ref{tab:decode} reports the decode run with scratch retained.

At four rows the fully packed operator took 88.1 microseconds, versus 68.6 for stock and 85.0 for the raw control in the experimental harness. The raw control accounted for most of the small-batch gap.

\paragraph{Acknowledgments and tools.} This study builds on SGLang, FlashInfer and their contributors. John Pezzulli designed the experiments and directed the Penny Royal project. Penny, the project's local AI agent, and OpenAI Codex assisted with implementation, investigation, benchmarking, data analysis and manuscript preparation.

\end{document}